\documentclass[a4paper,fleqn,final]{cas-dc}

\usepackage[T1]{fontenc}
\usepackage[utf8]{inputenc}
\usepackage[main=english]{babel}
\DeclareUnicodeCharacter{03C1}{\ensuremath{\rho}}
\DeclareUnicodeCharacter{03B2}{\ensuremath{\beta}}
\DeclareUnicodeCharacter{03BC}{\ensuremath{\mu}}
\DeclareUnicodeCharacter{03C4}{\ensuremath{\tau}}
\usepackage{textcomp}
\usepackage{hyperref}
\usepackage{amsmath,amssymb}
\usepackage{graphicx}
\usepackage{booktabs}
\usepackage{tabularx}
\usepackage{array}
\usepackage{calc}

\usepackage{threeparttable}
\usepackage{longtable}
\usepackage{adjustbox}
\usepackage[numbers,sort&compress]{natbib}
\usepackage{caption}
\usepackage{etoolbox}
\usepackage{placeins}
\usepackage{needspace}
\usepackage{stfloats}
\usepackage{xurl}
\usepackage{microtype}
\usepackage{lastpage}

\extrafloats{100}
\makeatletter
\g@addto@macro{\UrlBreaks}{\do\_\do\-\do\/\do\.\do\0\do\1\do\2\do\3\do\4\do\5\do\6\do\7\do\8\do\9}
\makeatother

\renewcommand{\ttfamily}{\rmfamily}
\AtBeginDocument{%
  \urlstyle{same}%
}

\usepackage{xcolor}
\definecolor{linknavy}{RGB}{0,70,127}
\hypersetup{
  colorlinks=true,
  linkcolor=black,
  citecolor=linknavy,
  urlcolor=linknavy,
  runcolor=linknavy
}

\AtBeginDocument{%
  \raggedbottom
  \setlength{\abovedisplayskip}{2pt plus 1pt minus 1pt}%
  \setlength{\belowdisplayskip}{2pt plus 1pt minus 1pt}%
  \setlength{\abovedisplayshortskip}{0pt}%
  \setlength{\belowdisplayshortskip}{2pt plus 1pt minus 1pt}%
}

\AtBeginEnvironment{table}{\let\sffamily\rmfamily}
\AtBeginEnvironment{figure}{\let\sffamily\rmfamily}
\AtBeginEnvironment{table*}{\let\sffamily\rmfamily}
\AtBeginEnvironment{figure*}{\let\sffamily\rmfamily}

\ExplSyntaxOn
\RenewDocumentCommand \firstname {}
  { \textcolor{black}{\seq_use:Nn \l_stm_au_seq { ~ }} }

\RenewDocumentCommand \emailauthor { m m }
   {
     \int_gincr:N \g_ead_int
     \seq_gput_right:Nn \g_stm_ead_seq
       {
         { \href{mailto:#1}{\rmfamily #1} }
         \parsename { #2 }
         \space(\eadauthor)
       }
     }

\cs_set:Npn \__first_footerline:
{
  \group_begin:
  \small
  \normalfont
  \ifnum\theblind>0\relax
  \else
  \__short_authors: :~
  \fi
  \itshape Preprint~submitted~to~Remote~Sensing~of~Environment
  \group_end:
}

\RenewDocumentCommand \printorcid { } { }

\cs_set:Npn \__first_head:
{
  \parbox[t]{\textwidth}
  {
    \rule{\textwidth}{0pt}
  }
}

\cs_set:Npn \__cas_head:
{
  \parbox{\textwidth}
  {
    \rule{\textwidth}{0pt}
  }
}

\cs_set:Npn \__cas_foot:
{
  \parbox[t]{\textwidth}
  {
   \rule{\textwidth}{.2pt}\\
   \small
   \normalfont
   \__first_footerline:
   \hfill Page~\thepage {}~of~ \lastpage
  }
}
\ExplSyntaxOff

\makeatletter
\ps@cas
\makeatother

\begin{document}

\makeatletter
\def\bstctlcite{\@ifnextchar[{\@bstctlcite}{\@bstctlcite[@auxout]}}
\def\@bstctlcite[#1]#2{\@bsphack
  \@for\@citeb:=#2\do{%
    \edef\@citeb{\expandafter\@firstofone\@citeb}%
    \if@filesw\immediate\write\csname #1\endcsname{\string\citation{\@citeb}}\fi}%
  \@esphack}
\makeatother
\bstctlcite{IEEEbsTcontrol}

\shortauthors{Narimani et al.}
\shorttitle{Broomrape GeoAI screening}

\title[mode=title]{Thermal-time-aligned GeoAI for season-long branched broomrape risk mapping in processing tomato using Sentinel-2 time series}

\author[1]{Mohammadreza Narimani}
\author[1]{Alireza Pourreza}
\cormark[1]
\ead{apourreza@ucdavis.edu}
\author[1]{Parastoo Farajpoor}
\author[2]{Mohsen B. Mesgaran}

\affiliation[1]{organization={Department of Biological and Agricultural Engineering, University of California, Davis},addressline={One Shields Avenue},city={Davis},state={CA},postcode={95616},country={USA}}
\affiliation[2]{organization={Department of Plant Sciences, University of California, Davis},addressline={One Shields Avenue},city={Davis},state={CA},postcode={95616},country={USA}}

\cortext[1]{Corresponding author}

\begin{abstract}
Branched broomrape (\emph{Phelipanche ramosa}) is a root-parasitic weed whose mostly subterranean development makes field-wide surveillance difficult. This study presents a thermal-time-aligned GeoAI framework for season-long screening of California processing-tomato fields from Sentinel-2 surface-reflectance time series. Enhanced Vegetation Index trajectories were used only to identify crop-season and canopy pixels. Daily weather data converted calendar time to cumulative growing degree days (GDD) from crop establishment, and each 12-band trajectory was smoothed, interpolated, and sampled at 100-GDD intervals. Five principal components were supplied to two class-conditional long short-term memory autoencoders trained separately on healthy- and broomrape-labeled field pixels. Their empirical reconstruction compatibilities were combined into a signed relative score that supported 10~m seasonal maps and field-median decisions. The development corpus contained 75 field-years from 2021--2024 (51 healthy, 24 infested; 158,141 valid pixels). Class separation was visible by approximately 500 GDD, was greatest near 1000 GDD, narrowed during the middle of the season, and increased again near 2000--2500 GDD. At 2500 GDD, a threshold selected on the development corpus produced 96.0\% apparent field accuracy, 87.5\% sensitivity, and 100\% specificity. A temporally independent 2025 grower cohort not used for fitting contained 30 fields and yielded 83.3\% accuracy, 85.7\% sensitivity, and 81.2\% specificity. As a deployment-scale demonstration, the frozen 2500-GDD scoring rule was also applied to a statewide LandIQ inventory of 4,651 California processing-tomato fields from 2024 (approximately 237,000 acres), yielding a continuous regional screening map for scouting prioritization. The framework is intended for regional screening and scouting prioritization, not stand-alone regulatory diagnosis.
\end{abstract}


\maketitle

\section{Introduction}

Branched broomrape (\emph{Phelipanche ramosa} (L.) Pomel) is an obligate, chlorophyll-deficient root parasite that obtains water, minerals, and assimilates through a haustorial connection to a host plant. Much of its life cycle occurs below the soil surface. Consequently, a field may already contain attached and enlarging parasites before shoots become visible to a scout. Once seed is produced, the small, persistent propagules can be moved with soil, equipment, water, animals, and field traffic, making prevention and containment central to management \citep{parker2012,fernandez2016,fernandez2020}.

The problem is especially consequential in processing tomato. Parasitism can reduce host biomass, chlorophyll content, photosynthetic performance, and reproductive allocation, while severe infestations may compromise harvest and increase the long-term seed bank \citep{mauromicale2008,osipitan2021}. California management studies have therefore emphasized integrated programs that combine surveillance, sanitation, crop planning, and stage-specific control rather than relying on a single tactic \citep{fatino2022,eizenberg2012}. Current state guidance also treats field risk as an operational concern for growers, processors, transporters, and regulators and explicitly links scouting and management to growing degree days (GDD) \citep{cdfa2026}. A monitoring system that can screen many fields repeatedly could help allocate limited ground-survey capacity, but it must be interpreted as prioritization evidence rather than proof of infestation.

Earth-observation time series are attractive for this purpose because they provide repeated, spatially continuous measurements without requiring a flight over every farm. This application sits within the broader evolution of precision agriculture \citep{pourreza2026evolution}. Agricultural remote sensing has progressed from single-date indices to parcel-scale time-series systems that track crop development across large areas \citep{mulla2013,weiss2020,defourny2019,belgiu2018,narimani2026c}. Sentinel-2 is particularly useful because its 10-60 m multispectral bands sample visible, red-edge, near-infrared, and shortwave-infrared regions at frequent revisit intervals \citep{drusch2012}. Yet three limitations are decisive for broomrape monitoring.

First, the parasite is not directly observed by an optical satellite while it is underground. The measurable target is the host canopy response, which is indirect and can overlap with water stress, nutrient limitation, disease, stand variability, soil background, and management effects. Leaf spectroscopy and imaging studies have shown that broomrape-associated host responses can be spectrally detectable before or around visible symptom development, but their expression is spatially sparse and temporally dependent \citep{narimani2025b,atsmon2022,atsmon2024,atsmon2025}. General plant-stress literature likewise cautions that spectral symptoms are rarely etiologically unique \citep{sankaran2010,mahlein2016}.

Second, calendar dates do not place different fields at equivalent biological stages. Tomato transplanting dates vary, and heat accumulation differs across locations and years. GDD expresses developmental time as accumulated temperature above a base threshold and is widely used to compare phenology across environments \citep{mcmaster1997,bonhomme2000,trudgill2005}. It has also been used to describe California processing-tomato seasons \citep{pathak2018} and to model underground-to-emerged transitions of branched broomrape itself \citep{ephrath2012,hosseini2026}. Aligning satellite observations by thermal time should therefore reduce a source of nuisance variation that is unrelated to infestation.

Third, available labels are weak. Growers and researchers may know that a field was healthy or broomrape-infested, but they rarely possess a contemporaneous 10~m infestation mask. Assigning a field label to every crop pixel creates label noise because infestation intensity varies within a field. This is a weakly supervised learning problem rather than conventional pixel classification \citep{zhou2018}. Related ground-based hyperspectral work has investigated GDD-aware gated-attention multiple-instance learning for Egyptian broomrape stress detection in tomato \citep{pourreza2026mil}. Sequence models can learn multitemporal crop behavior \citep{hochreiter1997,pelletier2019,saintefare2020,reichstein2019}, but a direct discriminative classifier can overfit field identity, season, or management when the number of independently labeled farms is limited. Class-conditional reconstruction offers a different question: how well does a trajectory conform to the temporal manifold learned from each class? Autoencoder-based anomaly methods have been used for multivariate sequences, although their scores require careful definition and calibration \citep{chandola2009,malhotra2016,pang2022,ruff2021}.

Our earlier work established the feasibility of GDD-aware broomrape sensing with drone and satellite sequences \citep{narimani2024,narimani2025a}. The present study moves from that proof of concept to a multi-year, field-scale framework with four methodological additions: (i) explicit separation of phenology extraction from broomrape scoring; (ii) conversion of irregular Sentinel-2 observations to a fixed transplant-relative 100-GDD grid; (iii) dual class-conditional long short-term memory (LSTM) autoencoders whose reconstruction compatibilities yield a signed relative score; and (iv) an independent grower-year evaluation in addition to transparent reporting of development-corpus performance. The objectives were to map the seasonal evolution of broomrape-like trajectories at 10~m, identify thermal-time windows in which healthy and infested fields diverge, and evaluate whether field-median scores can support regional screening. A final objective was to apply the frozen scoring pipeline to the 2024 statewide processing-tomato inventory as a regional screening demonstration.

\section{Materials and methods}\label{methods}

\subsection{Study system, intended use, and analytical units}

The study considered commercial processing-tomato fields in California's Central Valley. Exact field locations are withheld because field boundaries and infestation labels were supplied under grower confidentiality. The unit of agronomic labeling and final evaluation was a field-year. The 10 m Sentinel-2 pixel was the unit used to learn and map within-field temporal patterns.

The intended output is a screening layer for agencies, industry groups, crop advisers, and growers. A high broomrape-like score can be used to prioritize a field or zone for scouting, sanitation planning, or review of crop-rotation and equipment-movement practices. It is not a taxonomic detection of the parasite, a replacement for inspection, or a regulatory diagnosis. To make the same screening workflow accessible beyond the research archive, the dual LSTM autoencoder pipeline was also deployed as a web application (\url{https://www.digitalaglab.com/BroomrapeDetector}). Users can select a processing-tomato field, run the thermal-time-aligned Sentinel-2 analysis, and inspect field- and pixel-scale broomrape-likeness scores for scouting prioritization. This distinction is necessary because the model observes host-canopy trajectories and because other stressors can produce related spectral responses.

Two cohorts were kept conceptually distinct (Table 1). The development corpus comprised 75 labeled field-years from 2021-2024: 51 healthy and 24 broomrape-infested. It contained 158,141 valid crop pixels, corresponding to approximately 3,908 acres. Field labels were used to fit the class-conditional models and to select the reported field threshold. Performance on this corpus is therefore described as apparent or development performance, not as independent validation. The independent cohort comprised 30 fields from a single grower in 2025, including 16 healthy and 14 infested fields. These fields were not used for model fitting or threshold selection; predictions were archived before grower truth was joined.

\begin{table*}[!t]
\caption{Field-level cohorts and their analytical roles. The independent cohort was excluded from all fitting, preprocessing-parameter estimation, and threshold selection.}
\label{tab:cohorts}
\centering
\small
\begin{tabularx}{\textwidth}{@{}>{\raggedright\arraybackslash}p{0.22\textwidth}>{\raggedright\arraybackslash}p{0.11\textwidth}ccc>{\raggedright\arraybackslash}X@{}}
\toprule
\textbf{Cohort} & \textbf{Years} & \textbf{Healthy} & \textbf{Infested} & \textbf{Total} & \textbf{Role in study} \\
\midrule
Development corpus & 2021--2024 & 51 & 24 & 75 & Model fitting, score construction, and threshold selection \\
Independent Grower-2 cohort & 2025 & 16 & 14 & 30 & Temporally independent field-level evaluation only \\
Total & 2021--2025 & 67 & 38 & 105 & Development plus independent evaluation \\
\bottomrule
\end{tabularx}
\end{table*}

The development fields were distributed by year as follows: 17 in 2021 (10 healthy, seven infested), one infested field in 2022, 30 in 2023 (24 healthy, six infested), and 27 in 2024 (17 healthy, 10 infested). All valid pixels inside a field inherited its field label. This produced many pixel sequences but only 75 independent labeled development units; all performance claims are therefore made at field level.

\subsection{Sentinel-2 retrieval and radiometric preparation}

Sentinel-2 Level-2A surface-reflectance products were assembled from the beginning to the end of each calendar year. Level-2A was used instead of top-of-atmosphere radiance so that the time series represented atmospherically corrected surface reflectance. Scenes and pixels affected by cloud, cloud shadow, no-data regions, or obvious residual contamination were excluded. When more than one eligible acquisition represented nearly the same thermal-time position, the acquisition with the smaller sensor zenith angle was preferred to reduce cross-date viewing-geometry variation. This quality-control step was applied before temporal smoothing. The satellite imagery retrieval was performed using Kobin Crop Monitor platform (Kobin LLC, Sacramento, California).

Twelve bands were retained (Table 2). The cirrus band was excluded. Digital numbers were divided by 10,000, and bands with native 20 or 60 m resolution were resampled to a common 10 m grid aligned with the field raster. The model used the 12 reflectance variables; vegetation indices shown in the preprocessing figures were diagnostic products, not additional production-model inputs. Although this study operates at canopy scale, complementary leaf-spectral studies show that jointly modeled visible, near-infrared, and shortwave-infrared structure can encode biochemical, structural, and water-related variation \citep{farajpoor2025a,farajpoor2025b,chakraborty2025}.

\begin{table*}[!t]
\caption{Sentinel-2 surface-reflectance inputs. Center wavelengths and native resolutions follow the mission specification \citep{drusch2012}.}
\label{tab:bands}
\centering
\small
\begin{tabular*}{\textwidth}{@{\extracolsep{\fill}}lllll@{}}
\toprule
\textbf{Band} & \textbf{Common name} & \textbf{Center wavelength (nm)} & \textbf{Native resolution (m)} & \textbf{Model grid (m)} \\
\midrule
B1 & Coastal aerosol & 443 & 60 & 10 \\
B2 & Blue & 490 & 10 & 10 \\
B3 & Green & 560 & 10 & 10 \\
B4 & Red & 665 & 10 & 10 \\
B5 & Red edge 1 & 705 & 20 & 10 \\
B6 & Red edge 2 & 740 & 20 & 10 \\
B7 & Red edge 3 & 783 & 20 & 10 \\
B8 & Near infrared & 842 & 10 & 10 \\
B8A & Narrow near infrared & 865 & 20 & 10 \\
B9 & Water vapor & 945 & 60 & 10 \\
B11 & Shortwave infrared 1 & 1610 & 20 & 10 \\
B12 & Shortwave infrared 2 & 2190 & 20 & 10 \\
\bottomrule
\end{tabular*}
\end{table*}

Figure 1 illustrates the resulting clear-scene RGB sequence for an example broomrape-labeled field in 2023. The sequence spans initial canopy development, full cover, gradual decline, and post-harvest loss of vegetation. The RGB panels are included to establish what the satellite sees: the parasite itself is not visible, and the model must infer class compatibility from the host trajectory.

\begin{figure*}[!t]
\centering
\includegraphics[width=\textwidth,height=0.40\textheight,keepaspectratio]{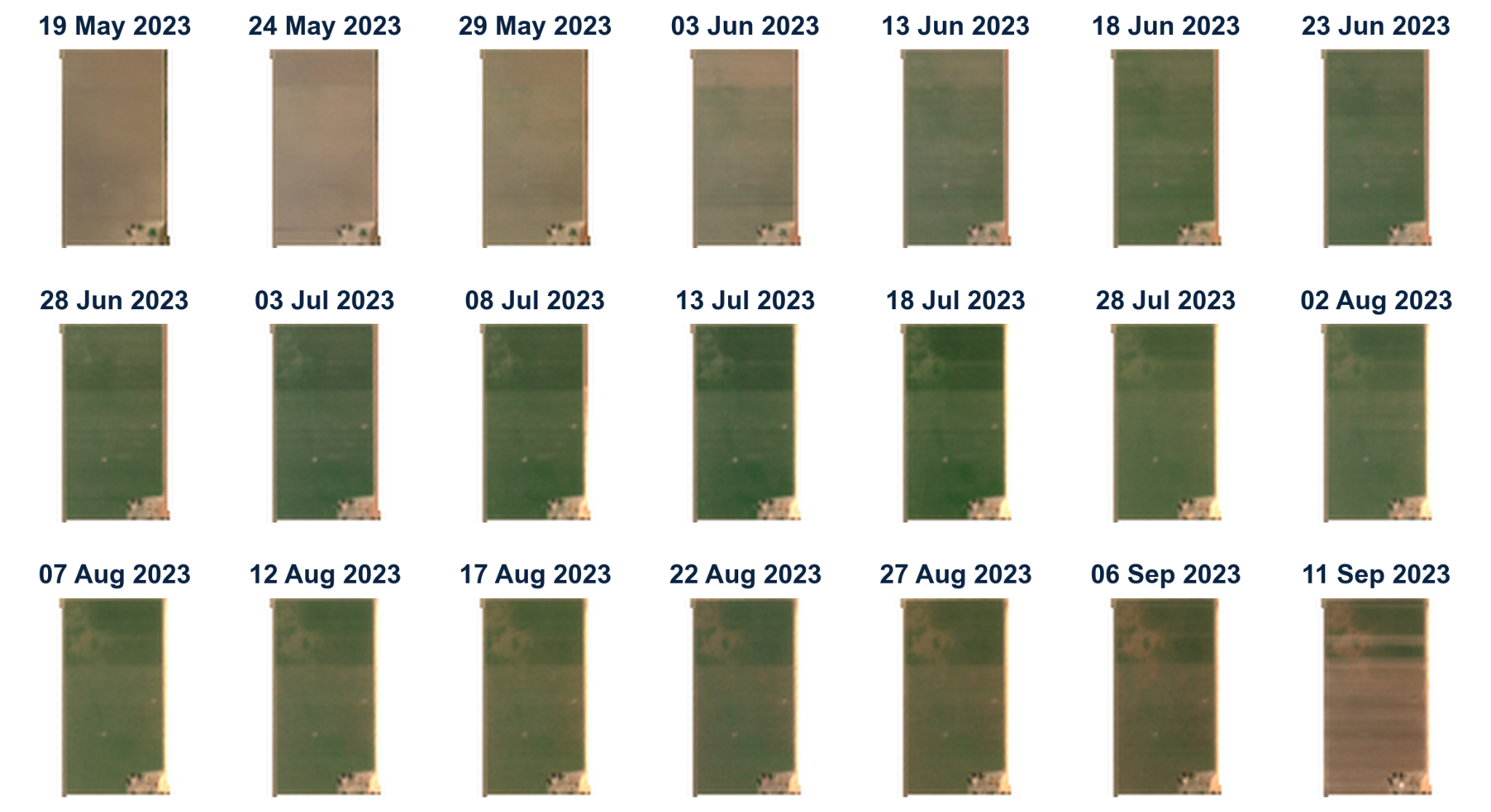}
\caption{Sentinel-2 RGB sequence for an example broomrape-labeled processing-tomato field from the crop-establishment proxy (19 May 2023) to the harvest/senescence proxy (11 September 2023). The panels are the original finalized figure and were not altered for this manuscript.}
\label{fig:1}
\end{figure*}

\subsection{EVI-based crop-season definition and canopy-pixel screening}

Crop-season bounds were estimated from the Enhanced Vegetation Index (EVI), which preserves sensitivity in dense canopies and reduces some background and atmospheric effects relative to a simple two-band ratio \citep{huete2002}. For reflectances \(\rho_{NIR}\), \(\rho_{red}\), and \(\rho_{blue}\), EVI was calculated as

\begin{equation}
EVI = 2.5\,\frac{\rho_{NIR} - \rho_{red}}{\rho_{NIR} + 6\rho_{red} - 7.5\rho_{blue} + 1},
\end{equation}

where \(\rho_{NIR}\), \(\rho_{red}\), and \(\rho_{blue}\) are B8, B4, and B2 surface reflectances, respectively. EVI was used for two preprocessing tasks only: defining a crop-development window and separating persistent crop-canopy trajectories from borders, soil, buildings, and other non-crop features. It was not supplied to the production LSTM autoencoders.

Pixel trajectories were examined relative to the robust field trajectory. Pixels that exhibited the expected rise, canopy plateau, and decline were retained. Persistently flat low-EVI trajectories and spatially coherent edge or infrastructure zones were removed. Extreme departures were screened conservatively so that weak or stressed canopy pixels were not automatically discarded. Figure 2 shows the field EVI family, robust central trajectory, candidate pixel classes at peak canopy, and the smoothed spatial zones. The purpose is to prevent roads, bare corners, and buildings from dominating a model that is intended to score tomato canopy.

\begin{figure*}[!t]
\centering
\includegraphics[width=\textwidth,height=0.40\textheight,keepaspectratio]{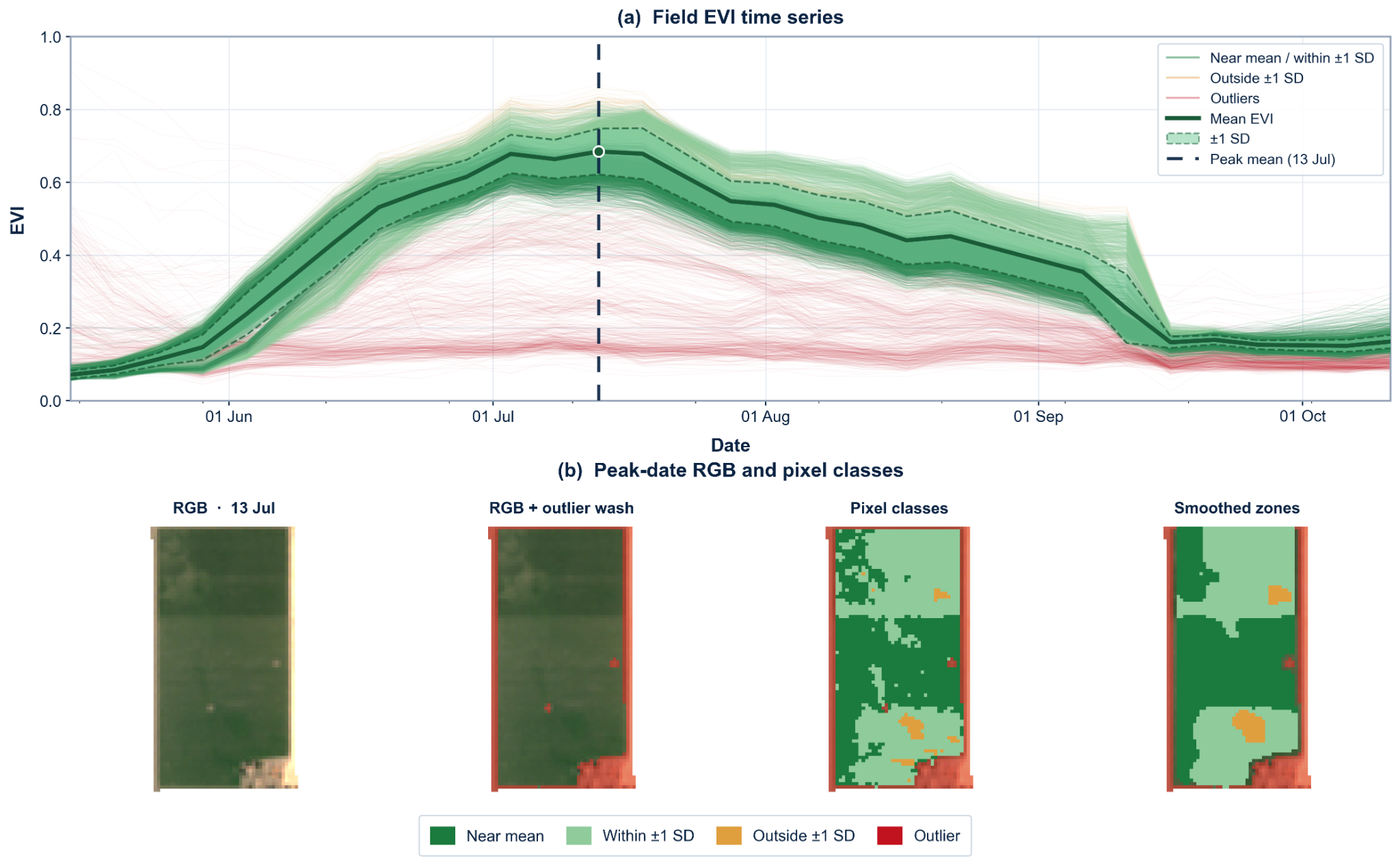}
\caption{EVI trajectories and peak-date pixel screening for the example field. The upper panel shows the robust field trajectory and departures from it; the lower panels show RGB, an outlier overlay, pixel classes, and spatially smoothed zones. EVI supports crop-pixel selection and is not a broomrape classifier.}
\label{fig:2}
\end{figure*}

The establishment proxy was identified from sustained positive change in the smoothed field-median EVI after the pre-season baseline. The end-of-season proxy was identified from the strongest sustained negative change followed by a low plateau. These are remote-sensing estimates of visible crop establishment and senescence/harvest, not certified transplanting and harvest dates. Rule-based candidates were quality controlled against the full-year curve and image sequence. The example field was bounded from 19 May to 11 September 2023 (Fig. 3). Phenology extraction from optical time series follows the broader principle that crop stages are better represented by curve shape than by a fixed calendar interval \citep{zhang2003,jonsson2004}.

\begin{figure*}[!t]
\centering
\includegraphics[width=\textwidth,height=0.40\textheight,keepaspectratio]{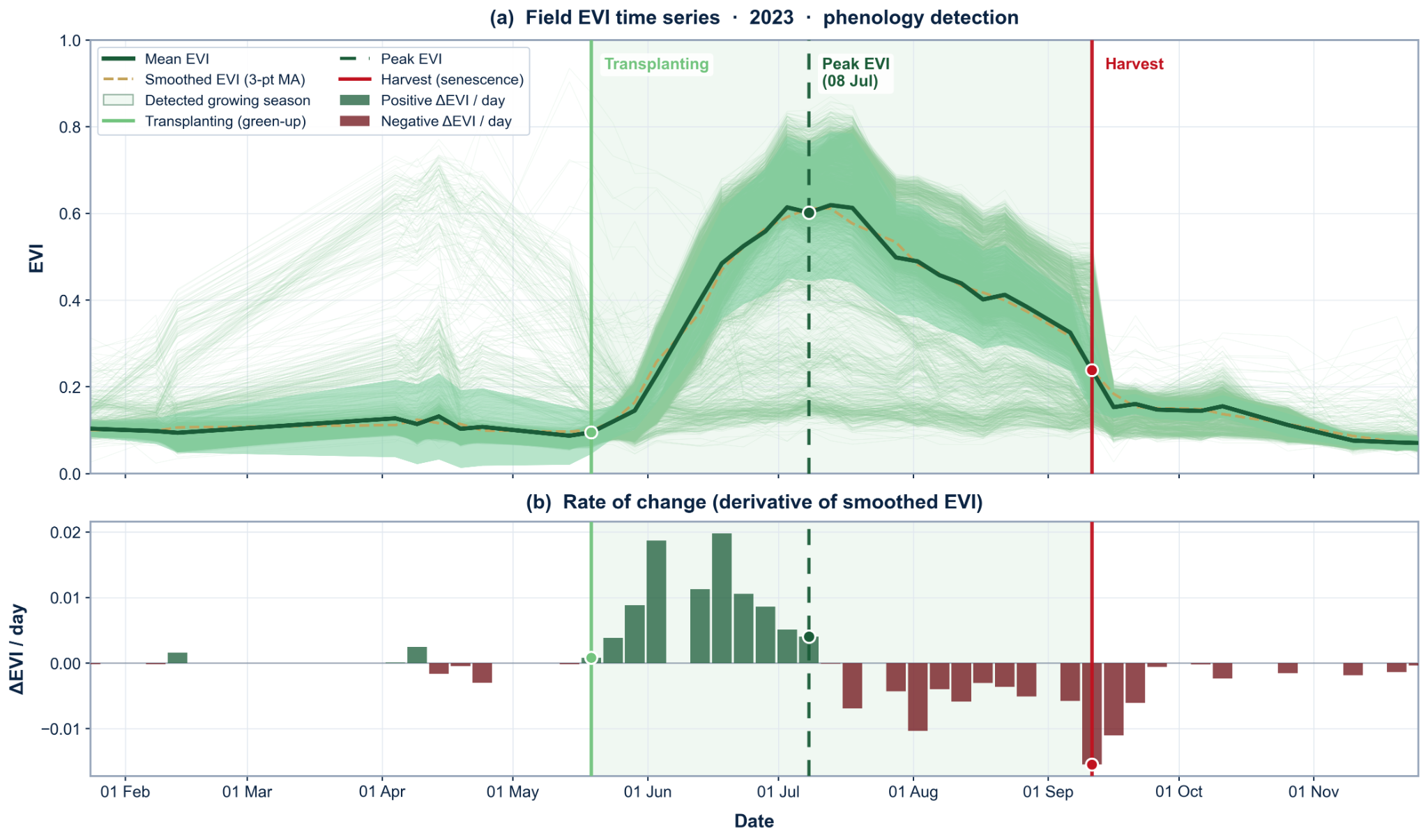}
\caption{Full-year EVI and the derivative of smoothed EVI for the example field. Sustained green-up defines the crop-establishment proxy; rapid canopy decline followed by a low plateau defines the harvest/senescence proxy. Only the shaded growing window is passed to thermal-time alignment.}
\label{fig:3}
\end{figure*}

\subsection{Thermal-time alignment}

Daily minimum and maximum air temperature were obtained for each field-year from the Open-Meteo historical weather service \citep{zippenfenig2023}. Daily GDD was calculated with a tomato base temperature of \emph{T\textsubscript{b}} = 50 $^{\circ}$F (10 $^{\circ}$C):

\begin{equation}
{GDD}_{d} = \max\left\{ 0,\frac{T_{\max,d} + T_{\min,d}}{2} - T_{b} \right\},
\end{equation}

where \(T_{\max,d}\) and \(T_{\min,d}\) are the daily maximum and minimum air temperatures on day \(d\). Accumulated thermal time was reset to zero on the crop-establishment proxy date \(d_{0}\):

\begin{equation}
{CGDD}_{d} = \sum_{k = d_{0}}^{d}{GDD}_{k}.
\end{equation}

Thus, 1000 GDD refers to 1000 heat units accumulated after the field-specific establishment proxy, not after 1 January. The example field accumulated approximately 3245 GDD between 19 May and 11 September (Fig. 4). The use of transplant-relative rather than calendar-year heat accumulation is important because it aligns crop development across fields while retaining the thermal signal associated with parasite phenology \citep{hosseini2026}.

\begin{figure*}[!t]
\centering
\includegraphics[width=\textwidth,height=0.40\textheight,keepaspectratio]{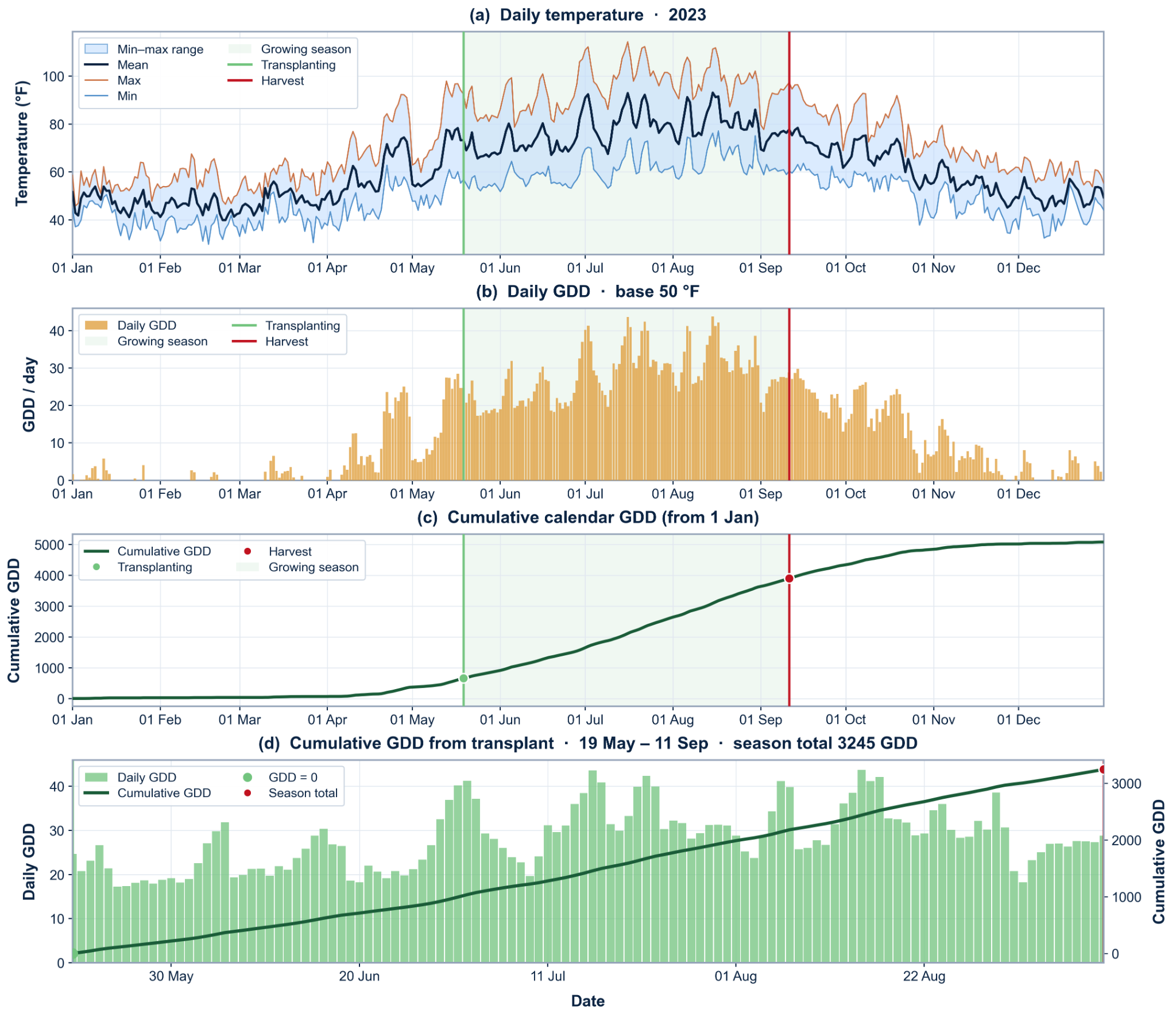}
\caption{Temperature and thermal-time construction for the example 2023 field: (a) daily minimum, maximum, and mean temperature; (b) daily GDD at a 50 degrees F base; (c) calendar-year cumulative GDD; and (d) cumulative GDD reset at the crop-establishment proxy and accumulated to the end-of-season proxy.}
\label{fig:4}
\end{figure*}

\subsection{Regularization to a fixed 100-GDD grid}

Sentinel-2 observations are irregular in thermal time because clear acquisitions occur at unequal GDD intervals. Directly feeding those observations to a fixed-length sequence model would confound missingness, revisit timing, and biology. Each band was therefore transformed from acquisition dates to the CGDD axis and regularized at

\begin{equation}
\mathcal{G} = \{ 0,100,200,\ldots,G_{\max}\},
\end{equation}

where \(G_{\max}\) is the last valid 100-GDD node within the field's growing window. Replicate or near-coincident observations were represented by a median value. Short internal gaps were filled by piecewise linear interpolation, and a Savitzky-Golay filter was used to suppress residual high-frequency noise while retaining seasonal shape \citep{savitzky1964,chen2004}. Values were not extended as biological observations beyond the retained crop window.

For variable \(j\) and GDD node \(g\), feature scaling was

\begin{equation}
z_{j,g} = \frac{x_{j,g} - \mu_{j}}{\sigma_{j}},
\end{equation}

where \(x_{j,g}\) is the smoothed reflectance, and \(\mu_{j}\) and \(\sigma_{j}\) are the mean and standard deviation estimated from the relevant development-class training pixels. The independent 2025 cohort was transformed with the stored training parameters. Thermal alignment, smoothing, interpolation, and scaling are therefore separate operations: CGDD aligns phenology, interpolation fills internal sampling gaps, Savitzky-Golay smoothing regularizes curve shape, and the z-score puts variables on comparable numerical scales.

Figure 5 follows one field from irregular satellite observations to the regularized representation. The heat map includes four vegetation indices for visual interpretation, whereas the production model used only the 12 reflectance bands. Across the development corpus, the stored 100-GDD archive contained 158,141 pixel trajectories. Sequence length varied with season duration; the common archive supported up to 44 nodes through 4300 GDD for the core tensor, while cutoff-specific models used prefixes available at the target GDD.

\begin{figure*}[!t]
\centering
\includegraphics[width=\textwidth,height=0.40\textheight,keepaspectratio]{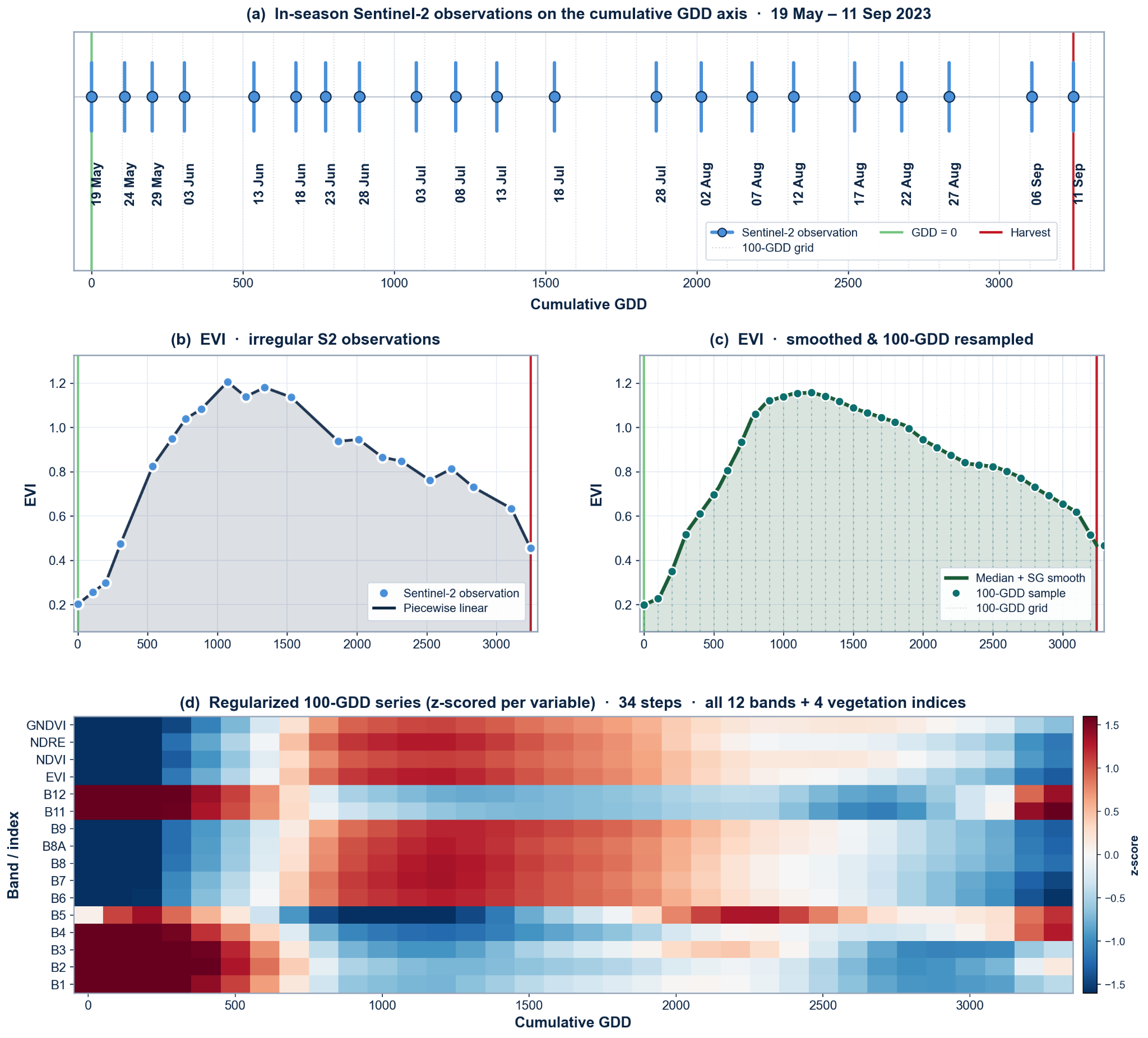}
\caption{Thermal-time regularization for the example field. (a) Sentinel-2 observations placed on the cumulative-GDD axis; (b) the irregular EVI series; (c) median aggregation, Savitzky-Golay smoothing, and sampling at 100-GDD nodes; and (d) the resulting standardized 12-band plus four-index diagnostic heat map. The production autoencoders use the 12 reflectance bands after PCA.}
\label{fig:5}
\end{figure*}

\subsection{Class-conditional PCA and LSTM autoencoders}

The 12 standardized reflectance variables are strongly correlated. Principal component analysis (PCA) was used to form a compact representation \citep{jolliffe2016}. At each GDD cutoff \(g\), separate imputation, scaling, and five-component PCA transforms were fitted for the healthy (\(H\)) and broomrape-labeled (\(B\)) development pixels. A test trajectory was consequently evaluated through both stored class pipelines.

For each class and cutoff, an LSTM autoencoder reconstructed the prefix from 0 to \(g\). LSTM cells were selected because their gated state can represent dependencies across long agricultural sequences \citep{hochreiter1997}. The encoder-decoder architecture was

\begin{align*}
\textbf{Encoder:}\quad &(T\times 5)\!\rightarrow\!\mathrm{LSTM}(64)\!\rightarrow\!\mathrm{LSTM}(32)\!\rightarrow\!\mathrm{Dense}(16),\\
\textbf{Decoder:}\quad &\mathrm{RepeatVector}(T)\!\rightarrow\!\mathrm{LSTM}(32)\!\rightarrow\!\mathrm{LSTM}(64)\\
&\quad\rightarrow\mathrm{TimeDistributed}[\mathrm{Dense}(5)].
\end{align*}

where \(T\) is the number of 100-GDD nodes in the prefix and five is the number of retained principal components. Models were optimized with Adam \citep{kingma2015} and mean squared reconstruction error. Training used a maximum of 30 epochs, batch size 512, dropout 0.2, a 16-unit bottleneck, and early stopping with patience five and restoration of the best weights. Ten percent of class pixels were withheld within training solely for early stopping. This split was not a field-level holdout and is not reported as validation performance. In total, 43 GDD cutoffs and two class models produced 86 networks.

For a transformed sequence \(\mathbf{x} \in \mathbb{R}^{T \times q}\) and class \(c \in \{ H,B\}\), reconstruction error was

\begin{equation}
e_{c}\left( \mathbf{x} \right) = \frac{1}{Tq}\sum_{t = 1}^{T}\left. \parallel\mathbf{x}_{t} - {\widehat{\mathbf{x}}}_{c,t} \right.\parallel_{2}^{2},
\end{equation}

where \(q = 5\) and \({\widehat{\mathbf{x}}}_{c,t}\) is the reconstruction from the autoencoder trained on class \(c\). The empirical distribution of development-training errors was

\begin{equation}
{\widehat{F}}_{c}(e) = \frac{1}{n_{c}}\sum_{i = 1}^{n_{c}}\mathbb{1}\left( e_{c,i} \leq e \right),
\end{equation}

where \(n_{c}\) is the number of class-\(c\) training sequences and \(\mathbb{1}( \cdot )\) is the indicator function. We define a rank-based reconstruction compatibility

\begin{equation}
p_{c}\left( \mathbf{x} \right) = 1 - {\widehat{F}}_{c}\left( e_{c}\left( \mathbf{x} \right) \right).
\end{equation}

This quantity is high when the error is small relative to the class training distribution. It is not a calibrated posterior probability and should not be interpreted as \(P\left( c \mid \mathbf{x} \right)\). The two compatibilities were combined along the axis perpendicular to the \(p_{H} = p_{B}\) diagonal:

\begin{equation}
I\left( \mathbf{x} \right) = \frac{p_{H}\left( \mathbf{x} \right) - p_{B}\left( \mathbf{x} \right)}{\sqrt{2}}.
\end{equation}

Positive \(I\) is more healthy-like and negative \(I\) is more broomrape-like. For maps, the equivalent broomrape-likeness display score was

\begin{equation}
S_{B}\left( \mathbf{x} \right) = - I\left( \mathbf{x} \right) = \frac{p_{B}\left( \mathbf{x} \right) - p_{H}\left( \mathbf{x} \right)}{\sqrt{2}},
\end{equation}

so larger \(S_{B}\) appears warmer/redder. The \(\sqrt{2}\) term expresses the signed distance scale along the class-contrast axis; it does not calibrate the score as probability.

The joint geometry of \(p_{H}\) and \(p_{B}\) is shown at six GDD cutoffs in Fig. 6. Points below the diagonal have \(p_{H} > p_{B}\) and are healthy-like; points above it have \(p_{B} > p_{H}\) and are broomrape-like. A relative score is preferable to a single-model error because a trajectory can be unusual for both classes, or broadly compatible with both, without providing strong class evidence.

\begin{figure*}[!t]
\centering
\includegraphics[width=\textwidth,height=0.40\textheight,keepaspectratio]{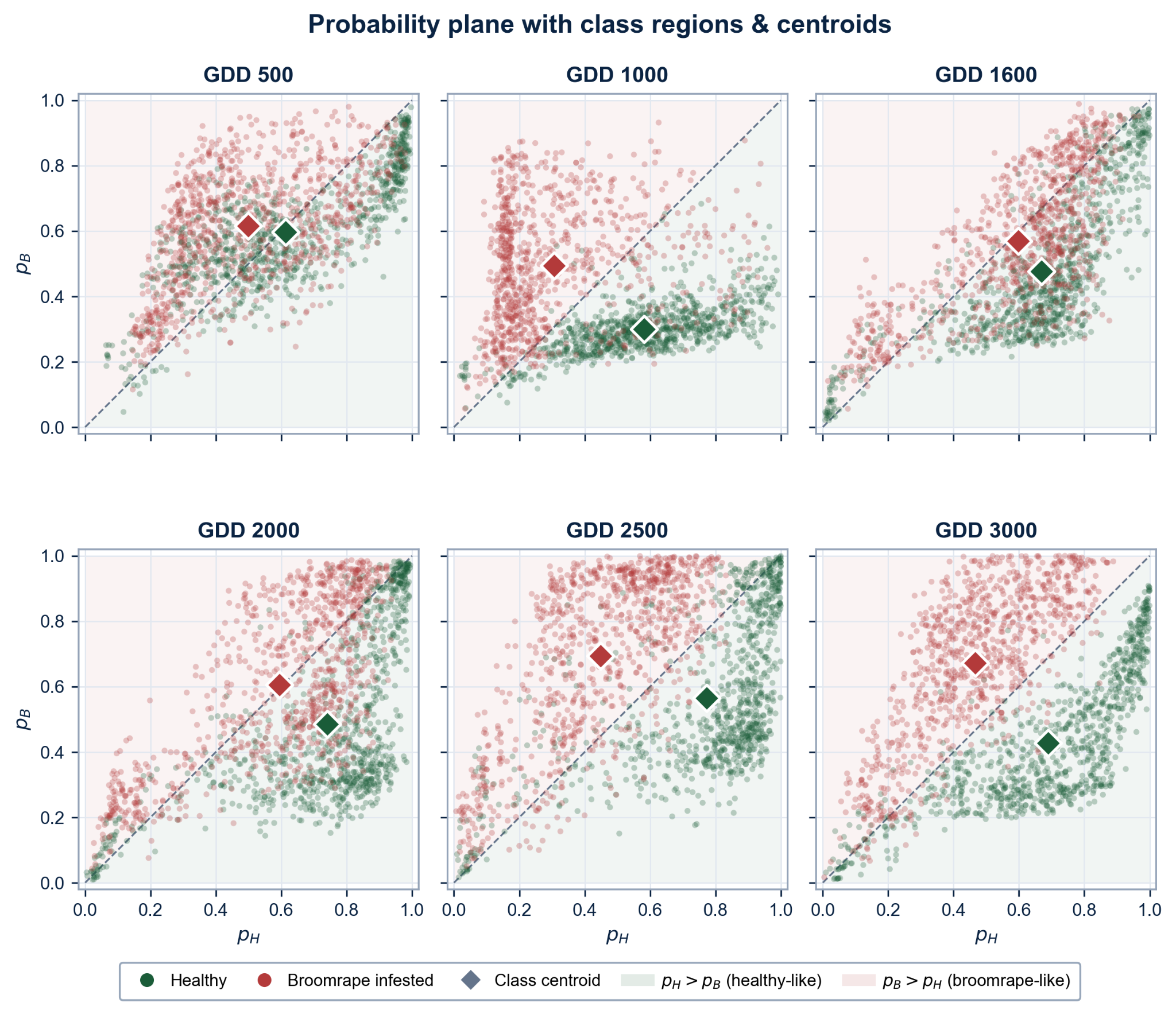}
\caption{Joint class-conditional reconstruction compatibilities at six cumulative-GDD cutoffs. The horizontal axis is compatibility with the healthy-trained model (\(p_{H}\)), the vertical axis is compatibility with the broomrape-trained model (\(p_{B}\)), and diamonds mark field-class centroids. The diagonal partitions healthy-like (\(p_{H} > p_{B}\)) and broomrape-like (\(p_{B} > p_{H}\)) regions.}
\label{fig:6}
\end{figure*}

\begin{table*}[!t]
\caption{Processing and model configuration. Parameters report the production archive rather than code-level file paths.}
\label{tab:model-config}
\centering
\small
\begin{tabularx}{\linewidth}{@{}>{\raggedright\arraybackslash}p{0.21\linewidth}>{\raggedright\arraybackslash}p{0.30\linewidth}>{\raggedright\arraybackslash}X@{}}
\toprule
\textbf{Component} & \textbf{Specification} & \textbf{Analytical purpose} \\
\midrule
Temporal axis & Crop-establishment-relative CGDD & Compare fields at similar thermal development \\
Sampling interval & 100 GDD & Fixed-length, interpretable temporal nodes \\
Spectral input & 12 Sentinel-2 Level-2A bands & Visible, red-edge, NIR, and SWIR host response \\
Dimension reduction & Five class-specific PCA components & Reduce correlation and model size \\
Sequence model & Dual class-conditional LSTM autoencoders & Learn healthy and broomrape-labeled trajectory manifolds \\
Optimization & MSE; Adam; batch 512; $\leq$30 epochs & Reconstruct temporal prefixes \\
Regularization & Dropout 0.2; early-stopping patience 5 & Limit overfitting within pixel-level training \\
Score & $I=(p_H-p_B)/\sqrt{2}$ & Signed healthy-like versus broomrape-like evidence \\
Alternative display score & $S_B=-I$ & Larger values denote greater broomrape likeness; Figure~\ref{fig:7} displays $I$ \\
\bottomrule
\end{tabularx}
\end{table*}

\subsection{Statewide screening demonstration on the 2024 processing-tomato inventory}\label{statewide-demo}

To test whether the same stored pipeline can operate as a regional screening layer beyond the labeled research corpus, the frozen 2500-GDD field-median scoring rule was applied to a statewide inventory of California processing-tomato fields compiled from LandIQ for the 2024 season. The inventory contained 4,651 fields and approximately 237,000 acres. Field-median scores were obtained for 4,631 successfully processed fields. Sentinel-2 Level-2A trajectories for each field were prepared with the same EVI-based season definition, transplant-relative GDD alignment, 100-GDD regularization, class-conditional PCA transforms, and dual LSTM autoencoders used elsewhere in this study. No statewide field was used to refit model weights or to retune the reported development threshold.

Because exhaustive ground-truth labels were not available for every inventory field, statewide outputs are reported as continuous screening scores rather than as validated infestation diagnoses. For cartographic display, field-median scores at 2500 GDD were mapped onto a Healthy--Uncertain--Infested color scale and aggregated to a regular spatial grid so that local farm density and elevated scores remain visible at state scale (Fig.~\ref{fig:10}). This demonstration addresses operational triage, not regulatory confirmation.

\subsection{Spatial mapping, field aggregation, and evaluation}

At each 100-GDD cutoff from 500 GDD onward, every retained crop pixel was transformed through both class pipelines, reconstructed by both autoencoders, and assigned \(I\) and \(S_{B}\). Cutoffs before 500 GDD were not mapped because canopy establishment and soil mixing left insufficient crop signal for operational interpretation. Pixel scores were assembled back to the 10 m raster. No claim of pixel-level accuracy is made because pixel-level infestation masks were unavailable.

A field score was the median pixel index at 2500 GDD. The median was selected to reduce sensitivity to isolated extreme pixels and residual edges. On the development corpus, the final rule was

\begin{equation}
{\widehat{y}}_{f} = \left\{ \begin{matrix}
B, & {median}_{r \in f}I_{r,2500} < - 0.026, \\
H, & {median}_{r \in f}I_{r,2500} \geq - 0.026,
\end{matrix} \right.
\end{equation}

where \(r\) indexes retained pixels in field \(f\). The cutoff and threshold were selected for highest field accuracy on the 75-field development corpus. Accordingly, those metrics quantify fit to the development corpus and are optimistic for deployment. The identical stored rule was then applied to the independent 2025 cohort without refitting.

Field-level accuracy, sensitivity to infested fields, specificity for healthy fields, positive predictive value, and F1 score were calculated from the confusion matrix. Wilson 95\% intervals were reported for binomial proportions. The F1 interval was not estimated because the archived summary did not retain resampling replicates.

\section{Results}

\subsection{Crop-season extraction and thermal-time representation}

The RGB sequence in Fig. 1 showed the full transition from exposed soil and sparse crop cover to a closed green canopy, followed by heterogeneous decline and harvest. This visual progression explains why a calendar-wide tensor would be inefficient: long pre-season and post-season periods contain little information about parasite-induced host response. EVI screening isolated the crop-shaped trajectories and removed persistent non-crop features while retaining a broad range of canopy vigor (Fig. 2).

For the example field, the derivative criterion placed visible crop establishment on 19 May and the sharp end-of-season decline on 11 September (Fig. 3). Resetting heat accumulation on 19 May transformed the same interval to approximately 0-3245 GDD (Fig. 4). Sentinel-2 observations that were irregular by date and GDD were then represented at 34 regularly spaced nodes for this field (Fig. 5). The resulting multi-band heat map retained the expected green-up, peak-canopy, and senescence structure while separating temporal alignment from feature scaling.

Across fields, this procedure prevented a nominal date in two years from being treated as the same crop stage when transplanting and temperature histories differed. The transformation also made the model output directly interpretable by thermal window: a map at 1000 GDD represents a comparable quantity of post-establishment heat accumulation in every field.

\subsection{Seasonal class-compatibility geometry}

At 500 GDD, healthy and infested points in the \(p_{H}\)-\(p_{B}\) plane overlapped substantially, although their centroids were already displaced across the diagonal (Fig. 6). Separation was strongest near 1000 GDD: broomrape-labeled points shifted toward high \(p_{B}\) and low \(p_{H}\), whereas healthy points formed a lower band with greater healthy-model compatibility. At 1600 and 2000 GDD, the clouds moved closer to the diagonal and overlap increased. By 2500 and 3000 GDD, class centroids were again well separated.

The seasonal pattern was not monotonic. A score measured once at an arbitrary date could therefore miss a period of stronger contrast or mistake a transient field stress for persistent broomrape-like behavior. The cutoff-specific model family preserved the information available up to each thermal stage and provided a sequence of evidence rather than one terminal classification.

\subsection{Pixel-scale evolution of broomrape infestation likeness}

\begin{figure*}[!t]
\centering
\includegraphics[width=\textwidth,height=0.40\textheight,keepaspectratio]{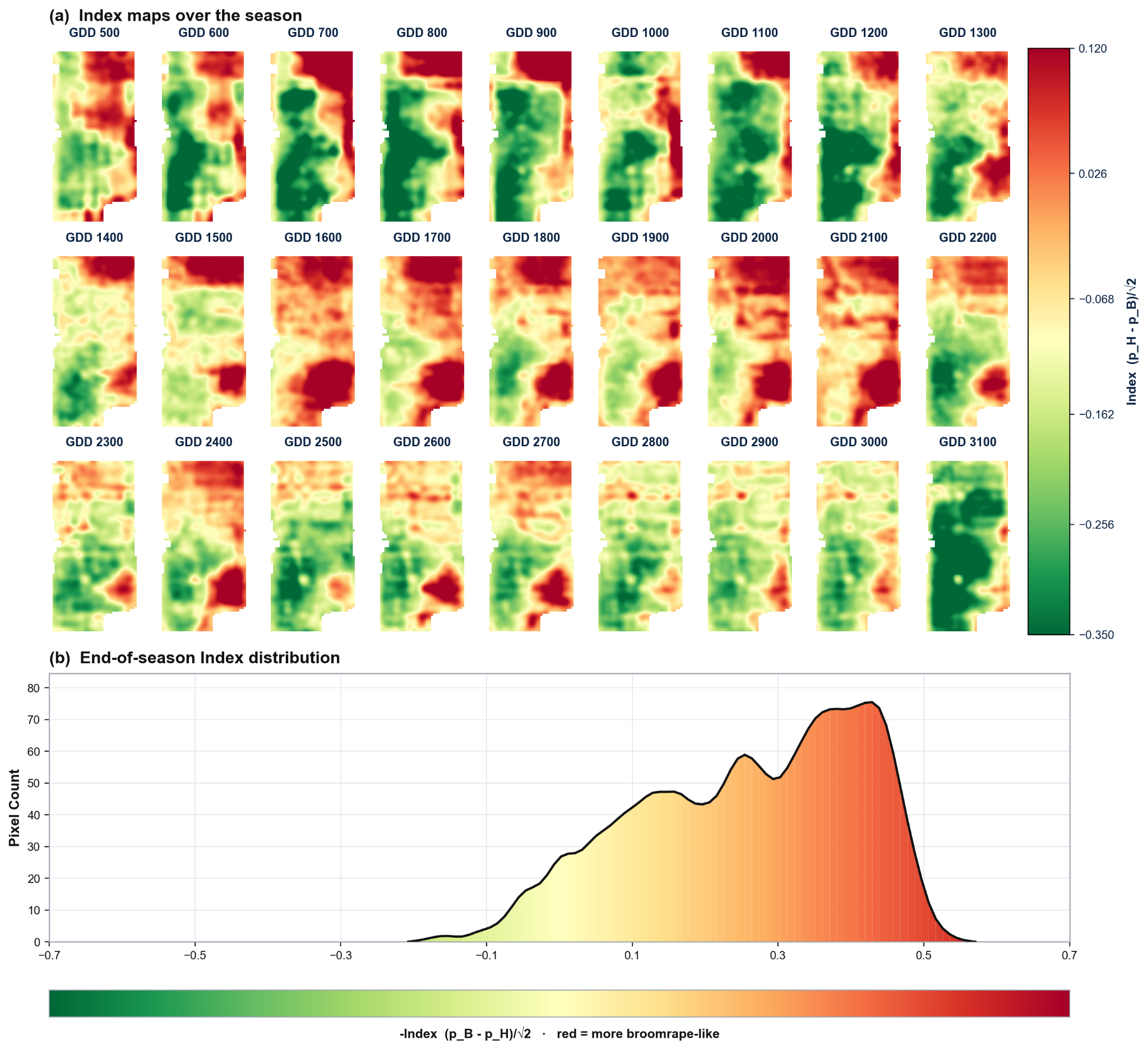}
\caption{Seasonal pixel-scale scoring for an example field. (a) Relative-index maps from 500 to 3100 GDD at 100-GDD increments. The displayed index is $I$, for which more negative values (red) are more broomrape-like and more positive values (green) are more healthy-like. (b) End-of-season index distribution at 3100 GDD. White regions are outside the retained crop-pixel mask or unavailable at that cutoff.}
\label{fig:7}
\end{figure*}

Figure~\ref{fig:7} shows $I$ maps for one field from 500 through 3100 GDD at 100-GDD increments. Spatial structure appeared early but changed in magnitude and extent through the season. Persistent warm zones occurred in several parts of the field during multiple intervals, while other areas shifted between neutral and healthy-like values. The maps did not simply reproduce a static soil or border pattern: zones expanded, contracted, and reappeared as additional temporal observations were incorporated.

The lower panel of Fig.~\ref{fig:7} summarizes the end-of-season pixel-score distribution. Because $I$ is continuous, it can support ranked scouting even when a binary farm threshold is not applied. A user may inspect the most negative-index zones first, compare them with field history, and collect confirmatory observations. These maps should not be read as validated infestation boundaries; they are weakly supervised host-response maps.

\subsection{Field-level separation through thermal time}

The field-median distributions in Fig. 8 confirmed the non-monotonic pattern observed in the probability plane. At 500 GDD, healthy fields were generally positive on \(I\), whereas infested fields were centered near or below zero, but the distributions overlapped. At 1000 GDD, the class medians and density modes were strongly separated. The contrast remained directionally consistent at 1600 and 2000 GDD but narrowed. Separation increased again at 2500 and 3000 GDD.

The data establish thermal windows of separability but do not identify a unique physiological cause for the mid-season narrowing. One plausible explanation is convergence in canopy appearance as hosts compensate, management affects vigor, or both classes approach high cover. Later divergence is consistent with cumulative parasitic demand and accelerated decline, but water, nutrient, disease, and harvest-timing differences can contribute. The model should therefore be interpreted as detecting a learned temporal syndrome associated with labeled infestation rather than a parasite-specific optical signature.

\begin{figure*}[!t]
\centering
\includegraphics[width=\textwidth,height=0.40\textheight,keepaspectratio]{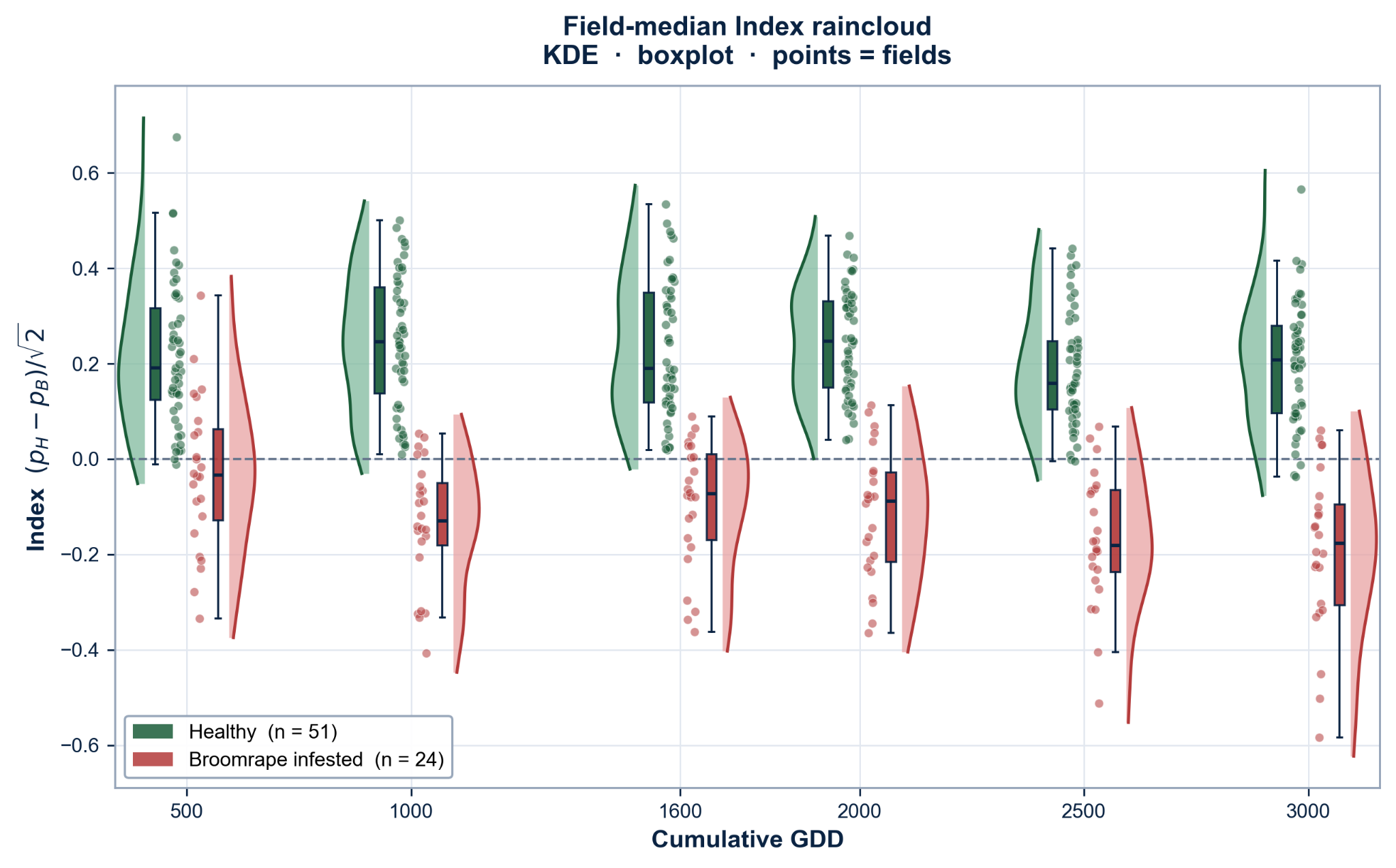}
\caption{Field-median relative index for all 75 development fields at six cumulative-GDD cutoffs. Each point is a field; half violins and boxplots show class distributions. Positive \(I\) is healthy-like and negative \(I\) is broomrape-like. Separation is visible at 500 GDD, strongest near 1000 GDD, narrower at mid-season, and stronger again at 2500-3000 GDD.}
\label{fig:8}
\end{figure*}

\subsection{Field-level development and independent performance}

At the selected 2500-GDD rule, the development corpus contained 51 true negatives, no false positives, three false negatives, and 21 true positives (Fig. 9). Apparent accuracy was 96.0\% (95\% Wilson interval 88.9-98.6\%), sensitivity was 87.5\% (69.0-95.7\%), specificity was 100\% (93.0-100\%), positive predictive value was 100\% (84.5-100\%), and F1 was 93.3\% (Table 4). These values describe the corpus used to develop the score and choose the threshold.

\begin{figure*}[!t]
\centering
\includegraphics[width=\textwidth,height=0.40\textheight,keepaspectratio]{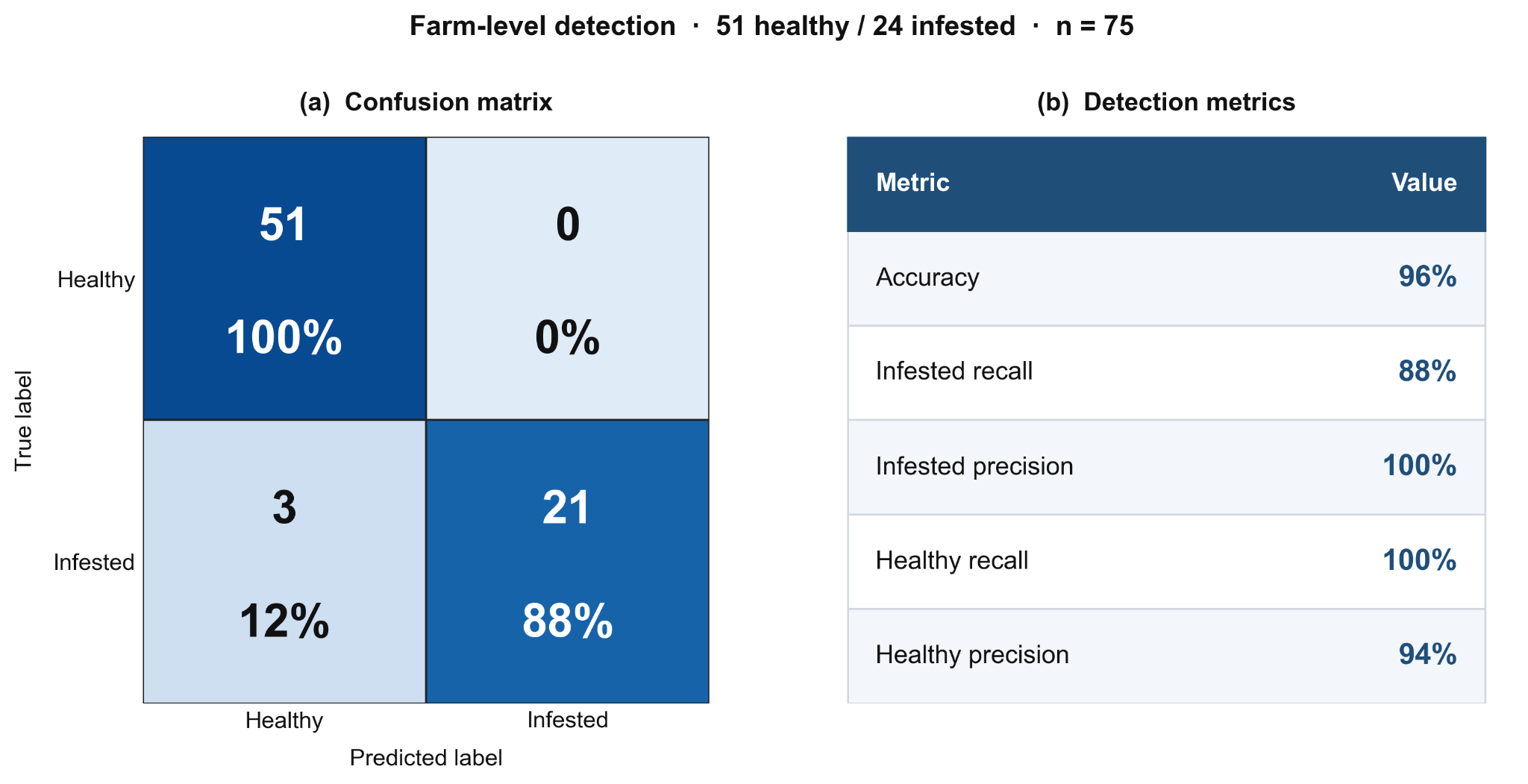}
\caption{Field-level confusion matrix and development metrics for the 75-field corpus at 2500 GDD. A field was called infested when its median \(I\) was below -0.026. Because the threshold was selected on this corpus, the figure reports apparent development performance rather than independent validation.}
\label{fig:9}
\end{figure*}

The independent 2025 Grower-2 cohort contained 30 fields and was not used during fitting. Application of the frozen pipeline and rule produced 12 true positives, 13 true negatives, three false positives, and two false negatives. Accuracy was 83.3\% (66.4-92.7\%), sensitivity 85.7\% (60.1-96.0\%), specificity 81.2\% (57.0-93.4\%), positive predictive value 80.0\% (54.8-93.0\%), and F1 82.8\% (Table 4). The independent result was lower than the apparent development result, as expected, but retained useful discrimination under a new year and grower management context.

\begin{table*}[!t]
\caption{Field-level performance. Confidence intervals are Wilson intervals for binomial proportions. The development column is apparent performance; the 2025 Grower-2 column is an independent field-level test.}
\label{tab:performance}
\centering
\small
\begin{tabularx}{\textwidth}{@{}>{\raggedright\arraybackslash}p{0.20\textwidth}>{\centering\arraybackslash}X>{\centering\arraybackslash}X@{}}
\toprule
\textbf{Item} & \textbf{2021--2024 development corpus} & \textbf{2025 Grower-2 independent cohort} \\
\midrule
Evaluation status & Threshold selected on the same 75 fields & Excluded from fitting and threshold selection \\
Field class balance & 51 healthy / 24 infested & 16 healthy / 14 infested \\
TN / FP / FN / TP & 51 / 0 / 3 / 21 & 13 / 3 / 2 / 12 \\
Accuracy, \% (95\% CI) & 96.0 (88.9--98.6) & 83.3 (66.4--92.7) \\
Sensitivity, \% (95\% CI) & 87.5 (69.0--95.7) & 85.7 (60.1--96.0) \\
Specificity, \% (95\% CI) & 100.0 (93.0--100.0) & 81.2 (57.0--93.4) \\
Precision, \% (95\% CI) & 100.0 (84.5--100.0) & 80.0 (54.8--93.0) \\
F1 score, \% & 93.3 & 82.8 \\
\bottomrule
\end{tabularx}
\end{table*}

\subsection{Statewide screening of the 2024 processing-tomato inventory}\label{statewide-results}

\begin{figure*}[!t]
\centering
\includegraphics[width=\textwidth,height=0.40\textheight,keepaspectratio]{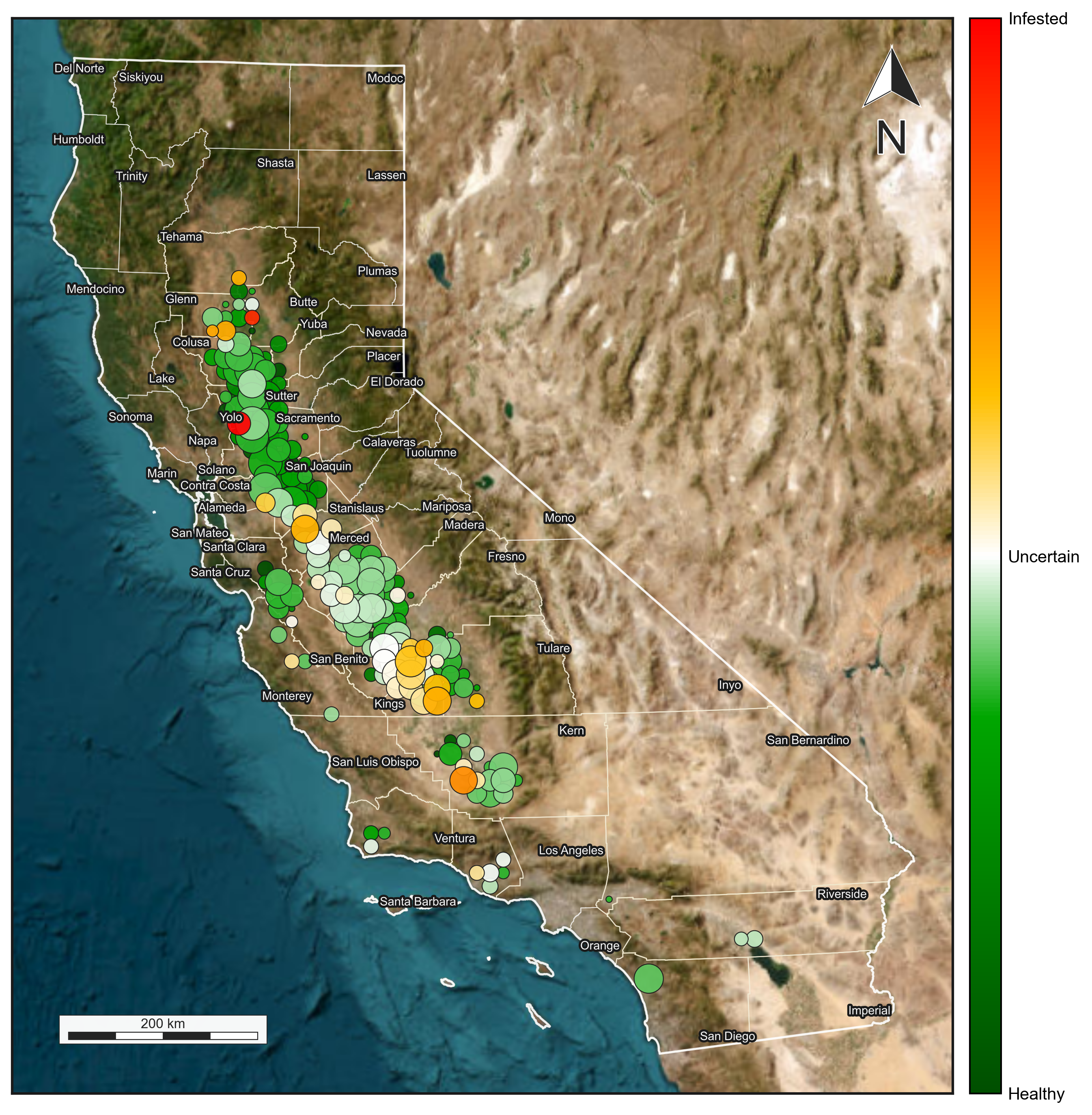}
\caption{Statewide screening map of California processing-tomato fields from the 2024 LandIQ inventory after application of the frozen 2500-GDD dual LSTM autoencoder pipeline. Bubbles summarize field-median Index scores on a Healthy--Uncertain--Infested color scale; bubble size is proportional to the number of fields in each grid cell. The map is intended for regional triage and does not constitute field-by-field regulatory diagnosis.}
\label{fig:10}
\end{figure*}

Application of the frozen pipeline to the 2024 LandIQ processing-tomato inventory produced field-median scores for 4,631 successfully processed fields. The statewide map in Fig.~\ref{fig:10} summarizes those scores as attention bubbles: marker size reflects the number of fields contributing to each grid cell, and color follows the same Healthy--Uncertain--Infested continuum used for within-field interpretation. Most of the production landscape remained healthy-like, while warmer cells were concentrated in portions of the Sacramento and San Joaquin Valleys and in a smaller set of coastal and southern production counties.

The map is a screening surface, not a census of confirmed infestations. Elevated scores can arise from broomrape-associated host trajectories or from other canopy stressors that overlap the broomrape-trained manifold. Its practical reading is therefore ranked attention: counties and local clusters with warmer aggregates identify where confirmatory scouting, sanitation review, and equipment-movement planning should be prioritized first.

\section{Discussion}

\subsection{Thermal time is part of the model, not a reporting convenience}

The central design choice was to compare crop trajectories at equal accumulated heat rather than equal date. In California processing-tomato systems, two fields observed on the same day can differ in transplant age and thermal exposure. Treating date as the sequence index forces a neural network to learn both crop development and infestation, increasing data demand and the chance of spurious year effects. The 100-GDD grid moves a known agronomic source of variation into preprocessing and leaves the model to represent departures from class-conditional development.

This alignment is biologically relevant to both host and parasite. GDD is an approximation rather than a mechanistic clock, and air temperature does not reproduce root-zone temperature exactly \citep{bonhomme2000,mcmaster1997}. Nevertheless, recent California experiments show that attachment, elongation, emergence, and flowering of \emph{P. ramosa} can be organized in transplant-relative thermal time \citep{hosseini2026}. The strong class contrast near 1000 GDD is therefore credible as a developmental window, although the present observational data do not assign it to one parasite stage. It may combine underground parasite demand, host response, canopy closure, and the increasing signal-to-background ratio of tomato vegetation. Comparable stage dependence has been reported for deficit irrigation in cantaloupe, where EVI and canopy-area differences emerged after canopy establishment \citep{aggarwal2026}.

A practical implication is that surveillance timing should be expressed in GDD windows. The first useful model contrast was visible near 500 GDD, while 1000 GDD provided the clearest early-season separation in this corpus. Later scoring near 2500 GDD was more suitable for stable field calls and end-of-season planning. These are not interchangeable objectives. A screening program can use earlier maps for prioritized visits and later maps for confidence, retrospective assessment, or planning for sanitation and rotation.

\subsection{Relative reconstruction compatibility under weak labels}

The dual-autoencoder formulation was designed for field labels that are reliable at the field scale but incomplete at the pixel scale. A healthy-trained autoencoder provides one reconstruction reference, but a high error alone cannot distinguish broomrape from clouds, bare soil leakage, irrigation failure, or an unseen cultivar. A second model trained on broomrape-labeled trajectories provides a competing reference. Their relative compatibility projects each pixel onto a healthy-versus-broomrape contrast while retaining continuous strength.

This approach belongs to the broader family of deep anomaly and one-class methods (Chandola, Banerjee, and Kumar 2009; Pang et al. 2022; Ruff et al. 2021), but its output is deliberately not named a posterior probability. Empirical CDF ranking makes errors comparable within each class model, yet it does not correct class prevalence, covariate shift, or model misspecification. The signed index is therefore a decision score. Calibration for a new production region should use field-level truth from that region and should report uncertainty.

The method also differs from a conventional supervised LSTM classifier. Deep temporal classifiers have performed well in crop mapping and agricultural time-series analysis \citep{pelletier2019,saintefare2020}, but they can exploit shortcuts when many spatially correlated pixels share one label. Reconstruction constrains the network to learn temporal structure, although it does not eliminate field-level confounding. The independent 2025 result is thus more informative than the near-perfect apparent specificity in the development corpus.

The present paper extends our earlier satellite proof of concept \citep{narimani2025a} in dataset scale, label formulation, model output, and evaluation (Table 5). The earlier study used a small balanced field set and a direct supervised sequence classifier with a broader feature stack. Here, the model learns separate class manifolds from 75 field-years, regularizes every sequence in thermal time, produces a score at each 100-GDD cutoff, and is evaluated on a separate grower-year. The 2024 drone study \citep{narimani2024} remains complementary: drone imagery can resolve within-row and plant-scale symptoms, whereas Sentinel-2 supports repeated screening over much larger areas.

\begin{table*}[!t]
\caption{Methodological distinction between the prior conference proof of concept and the present study.}
\label{tab:comparison}
\centering
\small
\begin{tabular}{@{}p{0.18\textwidth}p{0.40\textwidth}p{0.38\textwidth}@{}}
\toprule
\textbf{Aspect} & \textbf{Earlier satellite proof of concept \citep{narimani2025a}} & \textbf{Present study} \\
\midrule
Labeled fields & 10 fields (5 healthy, 5 infested) & 75 development field-years plus 30 independent 2025 fields \\
Learning target & Direct supervised field-label classification at pixel level & Weakly supervised class-conditional reconstruction and relative compatibility \\
Temporal representation & GDD-informed sequence with 48 time points & Establishment-relative 100-GDD grid with cutoff-specific models \\
Input representation & Spectral bands, indices, and retrieved traits & 12 surface-reflectance bands reduced to five PCA components \\
Spatial output & Pixel classifications & Continuous 10 m seasonal broomrape-likeness maps and field medians \\
External evaluation & Pixel test split within the proof-of-concept corpus & New grower-year field cohort excluded from fitting and threshold selection \\
\bottomrule
\end{tabular}
\end{table*}

\subsection{Regional surveillance value}

The strongest use case is not farm-by-farm replacement of scouting. It is regional triage. A state program, industry institute, processor, or crop adviser can screen many field boundaries at fixed GDD milestones, rank fields by median score, and inspect high-scoring zones within each field. This can make ground operations more targeted when personnel and travel time are limiting. The same map sequence can support discussions about field history, crop rotation, cleaning routes, and whether equipment should move from lower- to higher-risk fields. Statewide crop-mapping products based on analysis-ready geospatial embeddings can provide a field inventory for extending surveillance beyond pre-enrolled farms \citep{narimani2026b}. High-resolution NAIP mapping can complement crop identification by delineating farmland extent and visible boundaries \citep{narimani2026a}, although semantic farmland masks require field-boundary verification before parcel-level surveillance. The 2024 statewide LandIQ demonstration illustrates that role at production scale: the same frozen rule that was evaluated on the labeled cohorts can be run across thousands of tomato fields and returned as a ranked attention map (Fig.~\ref{fig:10}). Because most inventory fields lack contemporaneous infestation labels, the statewide product should be read as a prioritization layer that concentrates scarce scouting resources rather than as a verified distribution of branched broomrape.

This scale distinction matters for broomrape. Leaf spectroscopy, proximal sensors, and UAVs can provide detailed plant-level evidence, and prior work has demonstrated the value of thermal-time-resolved spectral features \citep{narimani2024,narimani2025b,atsmon2022,atsmon2024,atsmon2025}. Their coverage and logistics are less suited to continuous screening of an entire production region. Sentinel-2 cannot match their spatial detail, but it is routinely available and can be processed consistently across many farms. The operational role is therefore a cascade: satellite screening identifies fields and zones that merit closer UAV or ground inspection, after which management decisions rely on verified observations. Practically, this cascade is already available through the Digital Ag Lab Broomrape Detector web application (\url{https://www.digitalaglab.com/BroomrapeDetector}), which exposes the developed model so that growers, advisers, and agency users can test a farm and review ranked screening outputs before committing field visits.

The system also produces evidence over time rather than a single alert. A transient warm zone that disappears may reflect cloud contamination or short-lived stress; a zone that remains broomrape-like across multiple GDD windows deserves higher priority. Future deployment software should expose this persistence and show acquisition quality so that decision makers can distinguish stable trajectories from a score driven by one interpolated interval.

\subsection{Limitations and validation priorities}

The most important limitation is the absence of pixel-level infestation ground truth. Every crop pixel inherited a field label, although a labeled infested field can contain unaffected areas and a healthy-labeled field can contain undetected plants. The maps are consequently class-associated host-response surfaces, not validated parasite-density maps. Pixel-level validation will require georeferenced counts or infestation severity collected repeatedly through the season.

Second, the effective labeled sample size is the number of fields, not the number of pixels. Neighboring pixels share soil, cultivar, planting date, irrigation, weather, and management. The 10\% pixel holdout used for early stopping does not address this dependence. The development accuracy is further optimistic because the threshold was chosen on the same 75 fields. Future model selection should use grouped, leave-field-out or leave-grower/year-out validation with all pixels from a field kept together. The independent 2025 grower evaluation is encouraging, but one grower-year is not sufficient to characterize domain shift. Further tests should reproduce the shifts expected during deployment and report missed detections, false alarms, and reliability in relation to scouting decisions \citep{farajpoor2026}.

Third, the development corpus is unbalanced by year and label. The 2022 stratum contains one infested field and no healthy comparator. Cultivar, soil, irrigation, harvest timing, and management covary with year and grower. A larger factorial corpus is needed to separate those effects. Sampling or loss weighting by field may also be preferable to allowing large fields to contribute more pixel sequences.

Fourth, GDD alignment depends on an estimated crop-establishment date and gridded air temperature. Errors in the EVI season boundary shift every subsequent node. Root-zone temperature, upper developmental thresholds, and field microclimate were not represented. Sensitivity analyses across base temperatures, perturbed establishment dates, and alternative weather products would quantify this uncertainty.

Fifth, optical imagery is unavailable under cloud and smoke, and interpolation can smooth brief stress events. Cloud-related gaps and the potential value of optical-SAR and weather fusion recur across Sentinel-2 agricultural monitoring studies \citep{narimani2026c}. Quality-aware sequence models, explicit missingness channels, and fusion with Sentinel-1 may improve robustness. Added complexity should be evaluated at grouped field scale rather than only on pixels \citep{ma2019,kamilaris2018}.

Finally, broomrape is not the only cause of canopy decline. Water deficit, salinity, nutrient limitation, disease, poor stand, and harvest operations can move a trajectory toward the broomrape-trained manifold. The output must remain a screening score until independent scouting confirms the causal agent. The statewide LandIQ map inherits the same constraint at larger scale: warmer cells identify broomrape-like host trajectories and should trigger inspection rather than automatic confirmation. Deployment should monitor false positives and update calibration as management practices and satellite constellations change.

\section{Conclusions}

A season-long Sentinel-2 framework was developed to screen processing-tomato fields for canopy trajectories associated with branched broomrape. The method separates four tasks that are often conflated: EVI defines the crop window and canopy mask; cumulative GDD aligns biological time; interpolation and smoothing regularize irregular satellite observations; and dual class-conditional LSTM autoencoders score relative temporal compatibility. This structure produced interpretable 10 m maps from 500 GDD onward and identified strong field-level separation near 1000 GDD and again near 2500 GDD.

The selected 2500-GDD rule achieved 96.0\% apparent accuracy in the 75-field development corpus and 83.3\% accuracy in an independent 30-field 2025 grower cohort. The difference between those results is important: the first describes model development, while the second provides the current estimate of transfer to a new grower-year. The framework is most defensible as a regional screening and prioritization tool that directs confirmatory scouting, not as a stand-alone diagnosis. Application of the frozen pipeline to the 2024 LandIQ processing-tomato inventory yielded scores for 4,631 fields and further showed that the framework can generate a statewide screening map for triage, provided that elevated scores are followed by confirmatory scouting. The same model is publicly available for interactive farm-level testing at \url{https://www.digitalaglab.com/BroomrapeDetector}. Broader leave-grower/year-out validation and georeferenced infestation measurements are the next requirements for operational calibration.

\section*{CRediT authorship contribution statement}
Mohammadreza Narimani: Conceptualization, Methodology, Software, Formal analysis, Data curation, Visualization, Writing -- original draft. Alireza Pourreza: Conceptualization, Methodology, Supervision, Project administration, Funding acquisition, Writing -- review and editing. Parastoo Farajpoor: Investigation, Formal analysis, Data curation, Validation, Writing -- review and editing. Mohsen B. Mesgaran: Conceptualization, Methodology, Writing -- review and editing.

\section*{Funding}
The authors declare that no external financial support was reported for the research, authorship, and/or publication of this article.

\section*{Declaration of competing interest}
The authors declare that they have no known competing financial interests or personal relationships that could have appeared to influence the work reported in this paper.

\section*{Data and code availability}
The field boundaries, exact locations, and grower-provided infestation labels are not publicly available because they contain commercially sensitive information supplied under confidentiality agreements. De-identified aggregate results, model configuration files, and processing code are available from the corresponding author on reasonable request, subject to grower approval. An interactive implementation of the screening workflow is available at \url{https://www.digitalaglab.com/BroomrapeDetector}. This statement explains why the field-level research data cannot be deposited in a public repository.

\section*{Declaration of generative AI and AI-assisted technologies in the manuscript preparation process}
During the preparation of this work, the authors used Grammarly and ChatGPT for language editing, sentence refinement, manuscript formatting, reference integration, and visualization-related assistance. The authors reviewed and edited the assisted material and take full responsibility for the content of this article.

\section*{Acknowledgements}
The authors thank Kobin.com company for providing the satellite image retrieval and processing service; the participating California tomato growers for access to field records and the California Tomato Research Institute for project support.

\bibliographystyle{IEEEtranN}
\bibliography{references}

\end{document}